\documentclass{article}
\usepackage{iclr2027_conference,times}

\usepackage{amsmath,amsfonts,bm}

\def\eqref#1{equation~\ref{#1}}

\def\1{\bm{1}}

\DeclareMathAlphabet{\mathsfit}{\encodingdefault}{\sfdefault}{m}{sl}
\SetMathAlphabet{\mathsfit}{bold}{\encodingdefault}{\sfdefault}{bx}{n}

\usepackage{amsmath,amssymb,amsthm}

\theoremstyle{plain}

\theoremstyle{definition}

\DeclareMathOperator{\sfp}{softplus}

\newcommand{\Uth}{U_{\theta}}
\newcommand{\Rth}{R_{\theta}}
\newcommand{\Fth}{F_{\theta}}
\newcommand{\Ugrav}{U_{\mathrm{g}}}
\newcommand{\Uext}{U_{\mathrm{ext}}}
\newcommand{\Ustr}{U_{\mathrm{str},\theta}}
\newcommand{\Ucon}{U_{\mathrm{con},\theta}}
\newcommand{\Rstr}{R_{\mathrm{str},\theta}}
\newcommand{\Rcon}{R_{\mathrm{con},\theta}}
\newcommand{\Gstruct}{\mathcal{G}_{0}}
\newcommand{\Gcon}{\mathcal{G}_{\mathrm{con}}}
\newcommand{\Estruct}{\mathcal{E}_{0}}
\newcommand{\Eoo}{\mathcal{E}_{\text{o-o}}}
\newcommand{\Eoe}{\mathcal{E}_{\text{o-e}}}
\newcommand{\Acon}{\mathcal{A}_{\mathrm{con}}}

\newcommand{\restlen}{\ell^{0}}
\newcommand{\relu}{\varphi}

\newcommand{\pair}{p}                          %
\newcommand{\pairset}{\mathcal{P}}             %
\newcommand{\nodefield}{a}                     %
\newcommand{\ball}[1]{\mathcal{B}(#1,\, r)}    %
\newcommand{\objdesc}{z}                       %
\newcommand{\gaink}{g^{k}}
\newcommand{\gainc}{g^{c}}

\newcommand{\Sfree}{S_{\mathrm{free}}}          %
\newcommand{\imode}{\chi}                      %

\newcommand{\matmass}{\mathbf{M}}              %

\usepackage{booktabs}
\usepackage{graphicx}
\usepackage{wrapfig}
\usepackage{needspace}
\usepackage{algorithm,algpseudocode}
\algnewcommand{\Input}{\Statex \textbf{Input:}\enspace}
\algnewcommand{\Output}{\Statex \textbf{Output:}\enspace}
\usepackage{hyperref}
\usepackage{url}

\hypersetup{
  hidelinks,
  pdftitle={PNEO: Pairwise Neural Energy Operators for Scalable Collision Dynamics of 3D Deformable Objects},
  pdfauthor={Yixiong Jing, Ziyang Sun, Qizhen Ying, Guangming Wang, Brian Sheil}
}

\title{PNEO: Pairwise Neural Energy Operators\\
for Scalable Collision Dynamics\\
of 3D Deformable Objects}

\author{%
Yixiong Jing$^{1,*}$, Ziyang Sun$^{*}$, Qizhen Ying$^{2}$,
Guangming Wang$^{1,\dagger}$ \& Brian Sheil$^{1}$\\
$^{1}$University of Cambridge \qquad $^{2}$University of Oxford\\
$^{*}$Equal contribution. \qquad
$^{\dagger}$Corresponding author: \href{mailto:gw462@cam.ac.uk}{\texttt{gw462@cam.ac.uk}}%
}
\iclrfinalcopy

\begin{document}

\maketitle

\begin{abstract}
Accurate prediction of 3D deformable-object collision dynamics is important for robotic interaction, world model, and a broad range of engineering simulation problems. Numerical methods are accurate but become increasingly inefficient as the number of interacting objects grows. Learning-based simulators predict faster, but typically require training on large multi-object scenes to scale up, limiting generalisation to unseen object counts.
We introduce the \emph{Pairwise Neural Energy Operator} (PNEO), which learns collision dynamics from two-object interactions and composes the same learned interaction law across multi-object interactions. PNEO models the conservative energy exchange and dissipation of each contacting object pair using scalar potential and Rayleigh dissipation terms, which are summed over the contact graph to recover multi-object dynamics. This pair-local formulation makes the learned interaction law independent of scene cardinality.
Experiments show that a single PNEO trained only on two-object collisions transfers zero-shot across object count (up to 50), point-cloud resolution, and mechanical properties without retraining or fine-tuning. PNEO outperforms baselines across the main multi-object evaluation settings while maintaining stable trajectory, contact, and deformation accuracy as scene size increases.
\end{abstract}

\section{Introduction}
\label{sec:intro}
Predicting 3D dynamics of deformable objects is fundamental to a wide range of domains, including robotic manipulation~\citep{zhang2025real, li2025novaflow, xian2025empm}, physical reasoning~\citep{li2026neural, 11093799, physctrl2025}, and computer graphics~\citep{kim2022dynamic}. Accurately simulating the dynamics is challenging due to the coupled effects of deformation, contact, and rapidly changing interaction constraints. Numerical solvers, such as finite elements~\citep{sifakis2012fem}, the material point method~\citep{10.1145/2461912.2461948}, and particle discretisations~\citep{bender2015divergence}, address this complexity by discretising the governing mechanics and explicitly enforcing material and contact laws, enabling accurate simulation of the resulting dynamics. However, these methods become increasingly expensive as the number of interacting objects grows.

Learning-based simulators have emerged as a promising alternative to classical numerical methods by learning forward dynamics directly from data to reduce the simulation cost~\citep{hamiltonianNN2019, Lu2019LearningNO, raissi2019physics}. Among them, graph neural networks (GNNs) have become a predominant formulation for particle- and mesh-based dynamics, as graph representations naturally align with the discretised structure of simulated objects and their interactions. GNN-based simulators represent objects and the environment as graph nodes, with contact or interaction edges encoding inter-object relations~\citep{10.1145/3770855.3818862,pfaff2021learning,li2018learning,yu2024learning,anandkumar2019neural}. However, their memory and computational costs increase with the number of nodes and interaction edges, limiting scalability during both training and inference.

Recently, RigidFormer~\citep{rigidformer} demonstrated scalable dynamics prediction for scenes containing more than 200 rigid objects. This scalability benefits from the substantially lower-dimensional state space of rigid bodies compared with deformable objects. Moreover, its large-scale predictions rely on training scenes with comparable object counts, resulting in substantial training costs as scene scale increases. For deformable objects, existing neural dynamics models~\citep{sanchez2020learning,  han2022learning, yu2024learning} often couple object dynamics and inter-object interactions within a scene-level representation, limiting their ability to generalise to out-of-distribution (OOD) scenes with larger object counts. Neural physics engine (NPE)~\citep{chang2017a} demonstrated that learning shared pairwise interactions and composing them across objects can enable generalisation to unseen scene sizes. However, NPE was limited to simple 2D rigid-body systems and composed latent interaction embeddings to predict object-level motion without modelling the underlying interaction mechanics.

\begin{figure}[t!]
    \centering
    \includegraphics[width=0.8\linewidth]{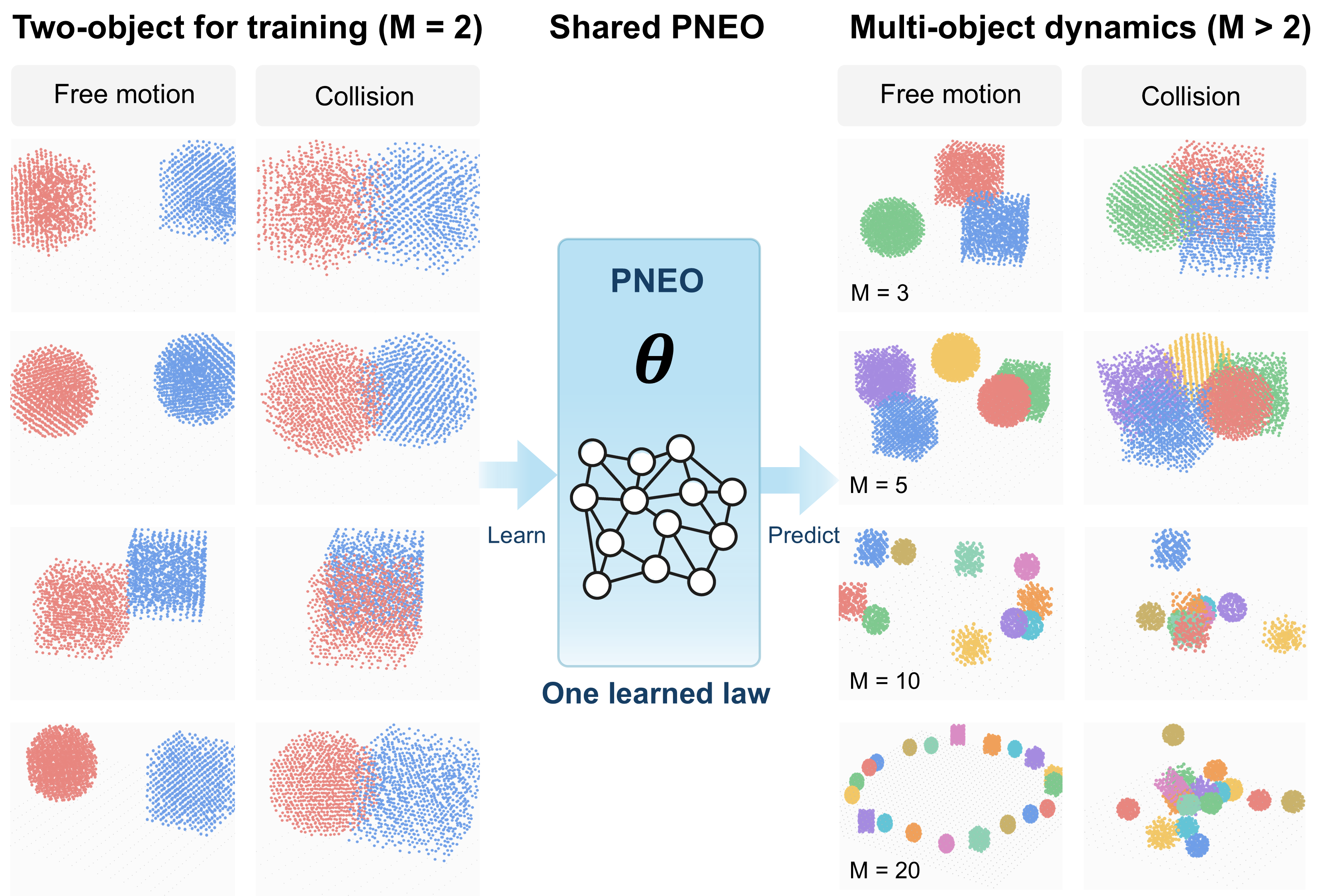}
    \caption{Overview of PNEO.}
    \label{fig:overview}
\end{figure}

By leveraging the compositional physics, we propose the \emph{Pairwise Neural Energy Operator} (PNEO) for the scalable 3D deformable object dynamics. PNEO learns the interaction laws between object pairs independent of scene cardinality as shown in Figure~\ref{fig:overview}. We decouple multi-object dynamics into object-local free motion and inter-object collisions, and further decompose collisions into pairwise contacts governed by local dynamic states, contact geometry, and mechanical properties.
Rather than composing latent interaction features, PNEO explicitly parameterises each pairwise interaction through a scalar contact potential and Rayleigh dissipation function learned from two-object collisions. These pairwise terms are summed over the dynamic contact graph and differentiated to recover multi-object dynamics. As scene size increases, only the contact graph changes, while the same learned pairwise law is reused across object counts. Our contributions are summarized as follows:
\begin{itemize}
    \item We formulate multi-object deformable collision dynamics as the composition of pairwise scalar potentials and Rayleigh dissipation energy terms, enabling the same learned interaction law to be reused over arbitrary contact graphs.

    \item We introduce the \emph{Pairwise Neural Energy Operator} (PNEO), which learns pair-local conservative and dissipative collision dynamics independently of scene cardinality.

    \item We demonstrate that a single model trained only on two-object collisions generalises without retraining to scenes containing up to 50 objects, outperforms competing learned simulators across the main multi-object settings, and transfers across point-cloud resolutions and varied mechanical properties.
\end{itemize}

\section{Related work}
\label{sec:related}

\paragraph{GNN-based neural dynamics.}
GNN-based methods discretise the simulated geometry into particles or mesh vertices as graph nodes, encode physical interactions between them through graph edges, and predict forward dynamics via message passing~\citep{battaglia2016interaction,li2018learning,belbute2020combining,rubanova2021constraint, sanchez2020learning, pfaff2021learning, evoMesh2025}. Subsequent works have leveraged certain symmetries of the physical system, i.e., geometric equivariance~\citep{satorras2021n, han2022learning, 10.1007/978-981-96-9884-4_21, egno2024} and mechanical equivariance~\citep{sharma2026physics} to improve consistency with the underlying mechanics.
To enable GNNs to model the complex contact dynamics of deformable bodies, several works introduce contact-aware graph constructions and specialised interaction mechanisms~\citep{pfaff2021learning, dubey2026graph, yu2024learning, 10.1145/3770855.3818862, ying2026nexus}.
However, these methods remain limited in scalability on 3D, as scaling to larger numbers of 3D deformable objects requires extensive training on large multi-object datasets and introduce substantial training cost due to the increasing complexity of contact dynamics.
To improve scalability, Neural Force Field~\citep{li2026neural} learns continuous object-level force fields and demonstrates OOD transfer to unseen rigid-body dynamics with up to nine objects. RigidFormer further scales 3D rigid-body collision prediction to more than 200 objects~\citep{rigidformer}, although the model relies on training on the dataset with comparable object counts. Both approaches derive their scalability from the low-dimensional dynamics of rigid-body motion. This compact representation does not directly extend to deformable bodies, which require modelling time-varying geometry and internal deformation.

\paragraph{Energy-based neural dynamics.}
Energy-based neural dynamics provide a physically structured alternative to predicting dynamics. Hamiltonian and Lagrangian neural networks learn scalar mechanical functions and recover dynamics through differentiation, introducing conservation structure that improves long-horizon consistency in conservative systems~\citep{hamiltonianNN2019, cranmer2020lagrangian,zhong2019symplectic, finzi2020simplifying}. However, classical Hamiltonian formulations assume conservative systems and cannot directly represent energy dissipation. Subsequent works therefore extend energy-based models with dissipation and external forcing to capture non-conservative dynamics~\citep{zhong2019dissipative, desai2021port, sosanya2022dissipative, zhong2021extending, deng2025denoising}. NEXUS~\citep{ying2026nexus} extends this energy-based view to contact-rich 3D deformable dynamics using conservative potentials and Rayleigh dissipation over structural and contact graphs, enabling composable physical effects, explicit control, and improved long-horizon predictions. However, NEXUS remains limited to small multi-object scenes, with scalability beyond five objects unexplored.

\section{Method}
\label{sec:method}

\subsection{Problem setup and overview}
\label{sec:setup}

Figure~\ref{fig:pneo_architecture}(a)-(d) summarises the architecture and the composition of pairwise interactions into multi-object dynamics.

\paragraph{Scene representation and mechanical properties.}
We consider a scene containing $M$ deformable objects interacting with one another within an otherwise static environment. Let $\mathcal O$ denote object labels with $|\mathcal O|=M$. Object $A\in\mathcal O$ is discretised by $N_A$ particles, and the dynamic scene state is represented by the stacked particle positions and velocities $x_t,v_t\in\mathbb{R}^{N\times 3}$ respectively.
The environment is represented by a fixed point cloud $x_{\mathrm{env}}$ with outward normals $n_{\mathrm{env}}$. Each dynamic particle has mass $m_i$, and we define the mass matrix as $\matmass=\mathrm{diag}(m_i)\otimes I_3$. Our method represents each object as a structural graph $\Gstruct=(\mathcal{V},\Estruct,\restlen)$, where $\mathcal{V}$ denotes its particles, $\Estruct$ contains intra-object structural connections, and $\restlen$ stores their rest lengths. The structural graph is constructed from the initial geometry and remains fixed throughout the rollout. Inter-object and object--environment interactions are instead represented by a dynamic contact graph
\begin{equation}
\Gcon(x_t)=\Eoo(x_t)\cup\Eoe(x_t),
\end{equation}
where $\Eoo$ and $\Eoe$ denote object--object and object--environment contact pairs, respectively, and are rebuilt from the current state during rollout. Figure~\ref{fig:pneo_architecture}(a) exemplifies the graph construction using a three-object scene. The mechanical properties and controls include object stiffness $k$, gravity $g$, and optional external forces $f^{\mathrm{ext}}_{i,t}$. We index the $T$ stored states by $t=1,\ldots,T$, with $(x_1,v_1)$ denoting the initial state. Given this state, geometry, and mechanical properties, our goal is to predict the remaining rollout
$\{x_t,v_t\}_{t=2}^{T}$.

\paragraph{Compositional neural energy dynamics.}
Our method aims to learn the local energy dynamics of two-body interactions from only a two-body collision dataset with a shared \emph{Pairwise Neural Energy Operator} (PNEO), and compose these learned interactions into multi-object dynamics through a collision graph. Given the $(x_t,v_t)$ and mechanical properties of two interacting objects, PNEO predicts the local coefficients governing their conservative and dissipative contact responses, thereby parameterising how energy is exchanged and dissipated during collision. The total interaction potential and Rayleigh dissipation decompose additively over active pairs, allowing multi-object dynamics to be composed by applying the same PNEO to each collision-graph edge and summing the resulting pairwise terms. Although PNEO is learned from two-body interactions, its pair-local and shared parameterisation ensures that increasing $M$ changes only the collision graph and the number of active pairwise evaluations, rather than the learned interaction law itself. Section~\ref{sec:energy_pair} develops the pairwise dynamics and PNEO, Section~\ref{sec:composition} extends them to arbitrary object counts, and Section~\ref{sec:integration} describes integration on forward dynamics and training.

\begin{figure}[t!]
\centering
\includegraphics[width=\textwidth]{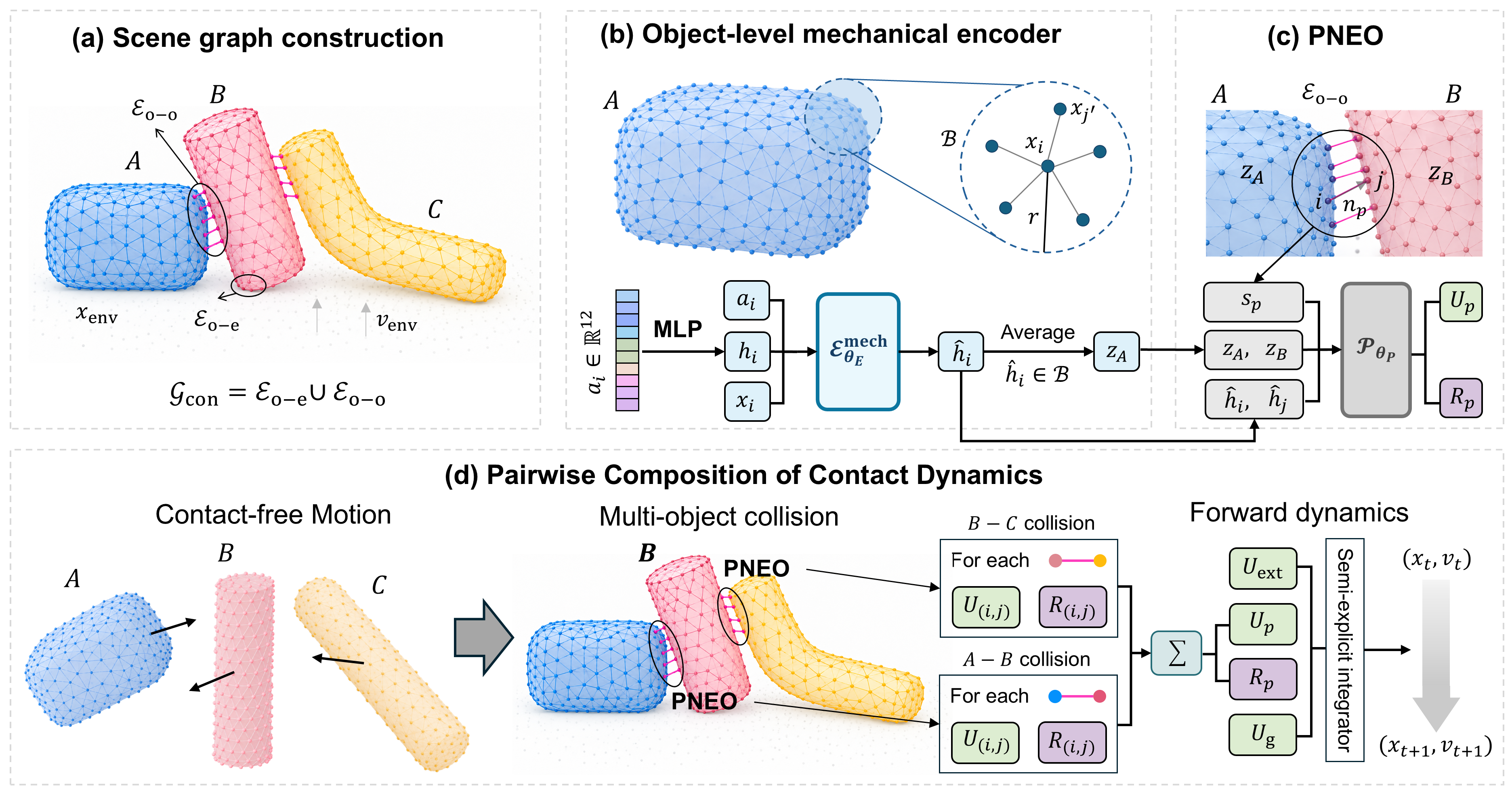}
\ifnum\value{figure}=0\relax
  \setcounter{figure}{1}
\fi
\caption{\textbf{PNEO architecture for compositional contact dynamics.}
(a) Scene graph construction for objects and the environment. (b) Object-local mechanical encoding, comprising pointwise feature mapping and neighbourhood aggregation. (c) PNEO for inferring the contact potential and dissipation between two interacting objects. (d) Composition and integration of multi-object dynamics using a shared interaction law learned from pairwise collisions.}
\label{fig:pneo_architecture}
\end{figure}

\subsection{Pairwise energy dynamics}
\label{sec:energy_pair}

\paragraph{Energy-based formulation.}

We formulate collision dynamics through scalar potential and Rayleigh dissipation functions rather than directly predicting the dynamics. The energy formulation enables interaction energies and dissipation to decompose additively because they are scalar terms. Differentiation preserves this decomposition because it is a linear operation, allowing pairwise interaction laws to compose into multi-object dynamics. It also provides a unified interface for physical control, as external controls (such as the gravity) can be incorporated as additive scalar potentials and differentiated together with the learned interaction terms. Let $\theta$ denote the learnable parameters of the neural models that parameterise the energy and dissipation terms. A potential $\Uth$ and a Rayleigh dissipation function $\Rth$ then define the force field:

\begin{equation}
\matmass\,\ddot{x}
= \Fth(x,\dot x)
= -\frac{\partial \Uth}{\partial x}(x)
  -\frac{\partial \Rth}{\partial v}(x,\dot x).
\label{eq:dynamics}
\end{equation}

The conservative and dissipative contributions are
\begin{equation}
\Uth = \Ugrav + \Uext + \Ustr + \Ucon,
\qquad
\Rth = \Rstr + \Rcon,
\label{eq:decomposition}
\end{equation}
where $\Ugrav$ is the gravitational potential, $\Uext$ represents prescribed external forcing, and $\Ustr,\Ucon$ and $\Rstr,\Rcon$ denote structural/contact potentials and dissipations, respectively. Let
$\pairset(x)=\Estruct \cup \Eoo(x) \cup \Eoe(x)$
denote the complete set of interacting pairs, with $\pair=(i,j)$ an unordered pair. The same dynamics can then be expressed in pairwise form as
\begin{equation}
\Uth(x)
= \Ugrav(x)+\Uext(x)
+ \sum_{\pair\in\pairset(x)} U_\pair(x),
\qquad
\Rth(x,v)
= \sum_{\pair\in\pairset(x)} R_\pair(x,v),
\label{eq:pairsum}
\end{equation}
where $U_\pair$ and $R_\pair$ denote the potential and dissipation associated with each structural or contact pair (e.g., $\Ustr + \Ucon$ and $\Rstr + \Rcon$, respectively).

\paragraph{Pairwise Neural Energy Operator.}
\label{sec:pair}
Consider two distinct objects $A,B\in\mathcal O$, with particle sets $\mathcal V_A$ and $\mathcal V_B$. For each candidate contact pair $\pair=(i,j)$ with $i\in\mathcal V_A$ and $j\in\mathcal V_B$, we denote its local contact state by
\begin{equation}
s_\pair
=
(\delta_\pair,n_\pair,v^n_\pair),
\label{eq:pairstate}
\end{equation}

where $\delta_\pair$, $n_\pair$, and $v^n_\pair$ denote the penetration depth, contact normal, and normal relative velocity, respectively. Their geometric definitions are provided in Appendix~\ref{app:contact_geometry}. Each particle in $\mathcal V$ is represented by the local mechanical field
\begin{equation}
\nodefield_i
=
\bigl[
x_i-x_i^0,\;
v_i,\;
\log m_i,\;
\tilde k_i,\;
g_{\mathrm{on}},\;
f^{\mathrm{ext}}_i
\bigr]
\in\mathbb{R}^{12},
\label{eq:nodefield}
\end{equation}
where $x_i^0$ denotes the fixed reference position of particle $i$, $\tilde k_i$ denotes its normalised log stiffness, and
$g_{\mathrm{on}}\in\{0,1\}$ indicates whether gravity is disabled or enabled. For a particle $i\in\mathcal V_A$, we define its object-local ball-query neighbourhood by $\ball{x_i} = \left\{j'\in\mathcal V_A: \|x_{j'}-x_i\|\le r \right\}$, where $r$ is a fixed physical radius and the centre particle $i$ is included. $j'$ represents the indexes of neighbours within object $A$, whereas $j$ denotes the contact endpoint on object $B$ as shown in Figure~\ref{fig:pneo_architecture}(b) and (c).
As shown in Figure~\ref{fig:pneo_architecture}(b), each $a_i$ is first projected to a mechanical latent representation $h_i$ by a learnable MLP. The object-level mechanical encoder $\mathcal E_{\theta_E}^{\mathrm{mech}}$ (we adapted the encoder of GNO~\citep{gno}) with learnable parameters $\theta_E$ (the detailed implementation is provided in Appendix~\ref{app:pneo_encoder}) then aggregates over $\ball{x_i}$ and returns encoded particle latents $\hat h_i$ together with an object descriptor $\objdesc_A$ by averaging on $\hat h_i$ from all particles.

\begin{equation}
\begin{aligned}
\bigl(\{\hat h_i\}_{i\in\mathcal V_A},\,\objdesc_A\bigr)
&=
\mathcal E_{\theta_E}^{\mathrm{mech}}
\left(
\{(x_i,\nodefield_i,h_i)\}_{i\in\mathcal V_A};
\{\ball{x_i}\}_{i\in\mathcal V_A}
\right),\,
\objdesc_A
&=
\frac{1}{|\mathcal V_A|}
\sum_{i\in\mathcal V_A}\hat h_i.
\end{aligned}
\label{eq:mechanical_encoder}
\end{equation}

$\mathcal E_{\theta_E}^{\mathrm{mech}}$ is shared across different objects to compute the mechanical representation (including $\{\hat h_j\}_{j\in\mathcal V_B}$ and $\objdesc_B$ shown in Figure~\ref{fig:pneo_architecture}(c)). Let $d_\pair=\|x_i-x_j\|$, we construct the pairwise feature to predict the interaction dynamics of two objects ($A$ and $B$) as,
\begin{equation}
\xi_\pair
=
\bigl[
\hat h_i,\;
\hat h_j,\;
\objdesc_A,\;
\objdesc_B,\;
d_\pair n_\pair,\;
d_\pair,\;
\delta_\pair,\;
v^n_\pair,\;
\tilde k_i,\;
\tilde k_j
\bigr].
\label{eq:pneo_input}
\end{equation}
where $\xi_\pair$ represents the learned mechanical context of both objects with their instantaneous contact geometry and stiffness properties. A shared pairwise head $\mathcal P_{\theta_P}$ then predicts the interaction parameters
\begin{equation}
\begin{bmatrix}
z^k_\pair\\
z^c_\pair
\end{bmatrix}
=
\mathcal P_{\theta_P}(\xi_\pair),
\qquad
\theta=\{\theta_{\mathrm{emb}},\theta_E,\theta_P\},
\label{eq:pneo}
\end{equation}

where $\theta_P$ denotes the parameters of $\mathcal P_{\theta_P}$ and $\theta$ collects all learnable parameters of PNEO. The outputs determine positive and dimensionless stiffness and damping gains $\gaink_\pair,\gainc_\pair$, which are scaled by the physical reference values (e.g., $\bar k_c$, $\bar c_c$) to give the contact stiffness $k_\pair$ and normal damping coefficient $c_\pair$:
\begin{equation}
\gaink_\pair
=
\frac{\sfp(z^k_\pair)}{\sfp(0)},
\qquad
\gainc_\pair
=
\frac{\sfp(z^c_\pair)}{\sfp(0)},
\qquad
k_\pair
=
\bar k_c\,\gaink_\pair,
\qquad
c_\pair
=
\bar c_c\,\gainc_\pair,
\label{eq:gains}
\end{equation}
where $\sfp$ denotes the softplus function~\citep{dugas2000incorporating}. The predicted coefficients parameterise the pairwise contact potential and Rayleigh dissipation shown in Figure~\ref{fig:pneo_architecture}(c),
\begin{equation}
U_\pair
=
\tfrac12\,w_\pair k_\pair
\relu(\delta_\pair)^2,
\qquad
R_\pair
=
\tfrac12\,w_\pair
\mathbf{1}[\delta_\pair>0]\,
c_\pair
\relu(-v^n_\pair)^2,
\label{eq:pairscalars}
\end{equation}
where $w_\pair$ is a prescribed contact-counting weight, equal to one for each distinct unordered contact pair. $\relu(u)=\max(u,0)$ is the positive-part function. The corresponding interaction forces are obtained by differentiation,
\begin{equation}
f_{i,\pair}
=
-\frac{\partial U_\pair}{\partial x_i}
-\frac{\partial R_\pair}{\partial v_i}
=
-f_{j,\pair}.
\label{eq:pairforce}
\end{equation}
The initial projection, $\mathcal E_{\theta_E}^{\mathrm{mech}}$, and $\mathcal P_{\theta_P}$ are learned from solely two-object collisions and subsequently shared across all objects, contact pairs, and scenes. Since neither their inputs nor parameter dimensions depend on the object count $M$, the learned pairwise interaction law can be applied directly to scenes with different numbers of objects. Structural interactions are parameterised separately on the fixed intra-object structural graph.

\subsection{Composing multi-object collision dynamics}
\label{sec:composition}

For active object--object contact pairs in the scene, the shared PNEO is applied to each edge
$\pair=(i,j)$ using $\xi_\pair$, with the object labels in~\eqref{eq:pneo_input} referring to the two endpoint objects of that edge. The resulting scalar contributions are summed as in~\eqref{eq:pairsum}, as illustrated in Figure~\ref{fig:pneo_architecture}(d).
At time $t$, a particle $i\in\mathcal V_A$ can simultaneously contact particles from several other objects. Let $\Omega_A=\mathcal O\setminus\{A\}$ denote the set of all objects other than $A$. For instance, in a scene containing objects $A$, $B$, and $C$, we have $\Omega_A=\{B,C\}$. For each $\sigma\in\Omega_A$, let $\mathcal C_i^{\,\sigma}(t)$ denote the set of particles of object $\sigma$ in active contact with $i$:
\begin{equation}
\mathcal C_i^{\,\sigma}(t)
=
\left\{
j\in\mathcal V_\sigma:
(i,j)\in\Gcon(x_t),\;
\delta_{(i,j)}(t)>0
\right\}.
\label{eq:cross_object_contacts}
\end{equation}
Here $\Omega_A$ contains object labels, while $\mathcal C_i^{\,\sigma}(t)$ contains particle indices and is empty when $i$ has no active contact with object $\sigma$.
For each detected contact edge $\pair=(i,j)$, PNEO constructs the $U_{(i,j)}$ and $R_{(i,j)}$ values from its predicted coefficients at the common scene state $(x_t,v_t)$. By differentiating the sum of these pairwise contributions, the total contact force on $i$ is:
\begin{equation}
f_i^{\mathrm{o-o}}(t)
=
-\frac{\partial}{\partial x_i}
\sum_{\sigma\in\Omega_A}\sum_{j\in\mathcal C_i^{\,\sigma}(t)}U_{(i,j)}
-\frac{\partial}{\partial v_i}
\sum_{\sigma\in\Omega_A}\sum_{j\in\mathcal C_i^{\,\sigma}(t)}R_{(i,j)}.
\label{eq:superposition}
\end{equation}
Our method combines the contact forces with the remaining contributions and uses a numerical integrator to roll out the coupled forward dynamics of all $M$ objects in the scene.

\subsection{Forward integration and training}
\label{sec:integration}

We perform forward dynamics over the full $M$-object system given $(x_1,v_1)$ using semi-explicit Euler integration with contact detection as shown in Figure~\ref{fig:pneo_architecture}(d).
At each contact substep, contact detection updates the graph from the current state, and the shared PNEO pairwise head is re-evaluated using these cached embeddings and the current contact geometry and relative velocities to obtain new $U_{i,j}$ and $R_{i,j}$ terms. These terms are added to the remaining energy and dissipation components following~\eqref{eq:superposition} and~\eqref{eq:decomposition}, differentiated to obtain the net force, and integrated to update all object states.
Appendix~\ref{app:integration_training} provides the full rollout algorithm, integration details, and training objective.

\section{Experiments}
\label{sec:experiments}

We evaluate whether PNEO, trained only on two-object interactions, generalises to larger and OOD settings. Section~\ref{sec:exp_setup} introduces the benchmark, metrics, and baselines. Section~\ref{sec:exp_main} compares PNEO with competing methods on multi-object rollout prediction. Section~\ref{sec:exp_scaling} evaluates zero-shot generalisation across object counts, mechanical properties, and input resolutions. Section~\ref{sec:exp_ablation} examines the rationale for two-object training. Finally, Section~\ref{sec:exp_efficiency} compares inference time and peak GPU memory usage.

\subsection{Experimental setup}
\label{sec:exp_setup}

\paragraph{Simulation benchmark.}
We construct scenes of deformable objects undergoing internal deformation, object--object collision, and floor contact under gravity, with optional local external forces. Each object is represented by 128 sampled particles, while the floor is represented by 1024 static points. Each trajectory contains 48 states at 24\,Hz and is generated using 32 simulator substeps per frame. Object stiffness is sampled from $k\in\{10,20,50,100,200,500\}$, with both homogeneous and heterogeneous assignments across objects. Further details of the dataset generation and simulator parameters are provided in Appendix~\ref{app:dataset_generation}.

\paragraph{Metrics.}
All methods are rolled out autoregressively from the same initial states under
identical prescribed controls. For a system containing $N$ dynamic particles, the
rollout position error at horizon $H$ is defined as
\begin{equation}
\mathrm{RE}@H
=
\frac{1}{N}\sum_{i=1}^{N}
\left\lVert
\hat{x}_{h,i}-x^\star_{h,i}
\right\rVert_2,
\qquad
h=\min(H+1,T),
\label{eq:rollout_error}
\end{equation}
where $x^\star_{h,i}$ is the ground-truth position of particle $i$ at frame $h$,
and $T=48$ denotes the number of stored states, indexed from the initial frame $t=1$ to the final frame $t=48$. $H$ denotes the prediction horizon and $h$ the corresponding frame index.
We report RE at $H\in\{6,12,24,48\}$, averaged over all evaluation episodes, in normalised object-length units. To assess contact quality, $\mathrm{Pen}@24$ measures the
maximum inter-object particle penetration over the first 24 predicted frames ($t=2,\ldots,25$):
$\max(0,2r_p-\|\hat{x}_{t,i}-\hat{x}_{t,j}\|_2)$ for particles belonging to
different objects, with $r_p=0.04$. Lower values indicate better performance
for both metrics. Strain error (S@H) is the mean absolute difference between
predicted and ground-truth edge strains, averaged over the inferred structural
graph and the $h-1$ predicted frames $t=2,\ldots,h$; lower is better.
Unless otherwise stated, we report the mean performance over three independent training seeds. Standard deviations for the main comparisons and object-count generalisation experiments are provided in Appendix~\ref{app:seed_variability}.

\paragraph{Baselines.}
We compare against SBC~\citep{dubey2026graph},
EqCollide~\citep{10.1145/3770855.3818862}, EGNO~\citep{egno2024},
MeshGraphNets~\citep{pfaff2021learning}, GNS~\citep{sanchez2020learning},
SGNN~\citep{han2022learning}, TIE~\citep{shao2022transformer}, and
DPI-Net~\citep{li2018learning}. All methods use the same simulation setup and
are evaluated on the same episodes at each object count. For EqCollide,
training on $M=2$ followed by fine-tuning at $M\in\{3,5\}$ yielded lower errors than training from scratch at the corresponding counts; we therefore
report the better fine-tuned results.

\subsection{Multi-object rollout prediction}
\label{sec:exp_main}

\begin{table}[t!]
\centering
\caption{Comparison with baselines trained at different $M$.
Our model is trained only at $M=2$ and evaluated zero-shot at $M\in\{3,5\}$.
Baselines are trained or fine-tuned on the corresponding target count.}
\label{tab:main_perM}
\resizebox{\textwidth}{!}{%
\begin{tabular}{lccccccccccccccc}
\toprule
& \multicolumn{5}{c}{$M=2$} & \multicolumn{5}{c}{$M=3$} & \multicolumn{5}{c}{$M=5$} \\
\cmidrule(lr){2-6}\cmidrule(lr){7-11}\cmidrule(lr){12-16}
Method
 & RE@6 & RE@12 & RE@24 & RE@48 & Pen@24
 & RE@6 & RE@12 & RE@24 & RE@48 & Pen@24
 & RE@6 & RE@12 & RE@24 & RE@48 & Pen@24 \\
\midrule
\textbf{Ours ($M{=}2$)} & \textbf{0.0003} & \textbf{0.0062} & \textbf{0.0637} & \textbf{0.1765} & \textbf{0.0077} & \textbf{0.0003} & \textbf{0.0086} & \textbf{0.0819} & \textbf{0.2014} & \textbf{0.0098} & \textbf{0.0015} & \textbf{0.0185} & \textbf{0.0970} & \textbf{0.2292} & \textbf{0.0103} \\
\midrule
SBC            & 0.0151 & 0.0424 & 0.1953 & 0.3792 & 0.0682 & 0.0134 & 0.0489 & 0.2592 & 0.5010 & 0.0711 & 0.0199 & 0.0649 & 0.2318 & 0.4943 & 0.0734 \\
EGNO           & 0.1224 & 0.4551 & 0.4762 & 0.6101 & 0.0680 & 0.1285 & 0.4692 & 0.5500 & 0.8518 & 0.0499 & 0.1282 & 0.4637 & 0.5072 & 0.7170 & 0.0699 \\
MeshGraphNets  & 0.0272 & 0.0736 & 0.2098 & 0.4266 & 0.0694 & 0.0331 & 0.0773 & 0.2702 & 0.5721 & 0.0727 & 0.0247 & 0.0738 & 0.1907 & 0.4151 & 0.0737 \\
GNS            & 0.0265 & 0.0728 & 0.2365 & 0.4168 & 0.0632 & 0.0304 & 0.0736 & 0.2989 & 0.6419 & 0.0712 & 0.0267 & 0.1050 & 0.2593 & 0.5414 & 0.0735 \\
EqCollide      & 0.0736 & 0.1347 & 0.2905 & 0.4808 & 0.0713 & 0.0690 & 0.1196 & 0.3092 & 0.6527 & 0.0746 & 0.0776 & 0.1547 & 0.2944 & 0.5119 & 0.0757 \\
SGNN           & 0.0340 & 0.1020 & 0.2821 & 0.4624 & 0.0704 & 0.0405 & 0.1004 & 0.2944 & 0.5997 & 0.0744 & 0.0667 & 0.1386 & 0.2642 & 0.4742 & 0.0744 \\
TIE            & 0.0813 & 0.2121 & 0.3327 & 0.4713 & 0.0415 & 0.0810 & 0.1826 & 0.3340 & 0.5997 & 0.0525 & 0.0738 & 0.1686 & 0.3170 & 0.5406 & 0.0639 \\
DPI-Net        & 0.1329 & 0.1800 & 0.3310 & 0.4342 & 0.0318 & 0.1559 & 0.2307 & 0.3583 & 0.6039 & 0.0213 & 0.1242 & 0.2391 & 0.3629 & 0.5953 & 0.0692 \\
\bottomrule
\end{tabular}}
\end{table}

Table~\ref{tab:main_perM} compares a single PNEO trained exclusively on two-object scenes with baselines trained or fine-tuned at the corresponding target object count.
PNEO achieves the lowest mean RE at all four prediction horizons and the lowest mean Pen@24 across all evaluated object counts.
Compared with the best-performing baseline at each object count, PNEO reduces RE@24 by 49.1\%--68.4\% and RE@48 by 44.8\%--59.8\%.
These improvements persist under zero-shot evaluation at $M=3$ and $M=5$, demonstrating that the interaction law learned from two-object scenes generalises effectively to larger multi-object systems. We further evaluate mechanical fidelity through strain errors in Table~\ref{tab:strain_baselines} of Appendix~\ref{app:multi_object_rollout}, where PNEO consistently outperforms all baselines across all prediction horizons.
Table~\ref{tab:zeroshot} provides additional zero-shot comparisons across object counts, while Table~\ref{tab:collision_aligned} evaluates prediction accuracy at and after the first object--object contact.

\subsection{Scalability and generalisation}
\label{sec:exp_scaling}

\begin{table}[H]
\begin{minipage}[t]{0.44\linewidth}
\vspace{0pt}
\centering
\scriptsize
\setlength{\tabcolsep}{2pt}
\caption{Zero-shot object-count scalability. A single PNEO trained only at $M=2$ is evaluated without retraining up to $M=50$.}
\label{tab:scalability}
\vspace{9pt}
\renewcommand{\arraystretch}{1.45345}
\begin{tabular}{@{}rcccccc@{}}
\toprule
& \multicolumn{4}{c}{RE@$H$} & Pen & S \\
\cmidrule(lr){2-5}
$M$ & 6 & 12 & 24 & 48 & @24 & @24 \\
\midrule
2  & 0.0003 & 0.0062 & 0.0637 & 0.1765 & 0.0077 & 0.0201 \\
3  & 0.0003 & 0.0086 & 0.0819 & 0.2014 & 0.0098 & 0.0196 \\
5  & 0.0015 & 0.0185 & 0.0970 & 0.2292 & 0.0103 & 0.0235 \\
10 & 0.0003 & 0.0024 & 0.0538 & 0.1333 & 0.0072 & 0.0137 \\
20 & 0.0007 & 0.0025 & 0.0502 & 0.1242 & 0.0063 & 0.0127 \\
50 & 0.0005 & 0.0015 & 0.0451 & 0.0789 & 0.0048 & 0.0115 \\
\bottomrule
\end{tabular}
\end{minipage}\hfill
\begin{minipage}[t]{0.54\linewidth}
\vspace{0pt}
  \centering
  \caption{Stiffness generalisation at $M=2$. We report mean RE@24 for homogeneous stiffness pairs $(k,k)$. The first three columns show stiffness values seen during training and the last three show unseen values.}
  \label{tab:stiffness-re24}
\scriptsize
\setlength{\tabcolsep}{2pt}
  \begin{tabular}{@{}lcccccc@{}}
    \toprule
    & \multicolumn{6}{c}{Stiffness $k$} \\
    \cmidrule(lr){2-7}
    Model & $10$ & $100$ & $500$ & $2000$ & $20000$ & $50000$ \\
    \midrule
    Ours          & \textbf{0.0814} & \textbf{0.0349} & \textbf{0.0910} & \textbf{0.0840} & \textbf{0.3409} & \textbf{0.3140} \\
    \midrule
    MeshGraphNets & \underline{0.1078} & \underline{0.0964} & \underline{0.1806} & \underline{0.2228} & \underline{0.4741} & 0.4971 \\
    GNS           & 0.1297 & 0.1557 & 0.2348 & 0.3469 & 0.6161 & 0.5396 \\
    SGNN          & 0.1705 & 0.1283 & 0.2235 & 0.3213 & 0.7523 & 1.3406 \\
    TIE           & 0.2145 & 0.1875 & 0.2693 & 0.3555 & 0.6537 & 0.6715 \\
    EGNO          & 0.2946 & 0.2829 & 0.3416 & 0.3844 & 0.5334 & 0.4868 \\
    DPI-Net       & 0.1842 & 0.1767 & 0.2638 & 0.3473 & 0.5575 & 0.6201 \\
    SBC           & 0.1338 & 0.1260 & 0.2146 & 0.2913 & 0.5952 & 0.7311 \\
    EqCollide     & 0.1517 & 0.1643 & 0.2487 & 0.3211 & 0.5188 & \underline{0.4728} \\
    \bottomrule
  \end{tabular}
\end{minipage}
\end{table}

\begin{figure}[t]
\centering
\includegraphics[width=\linewidth]{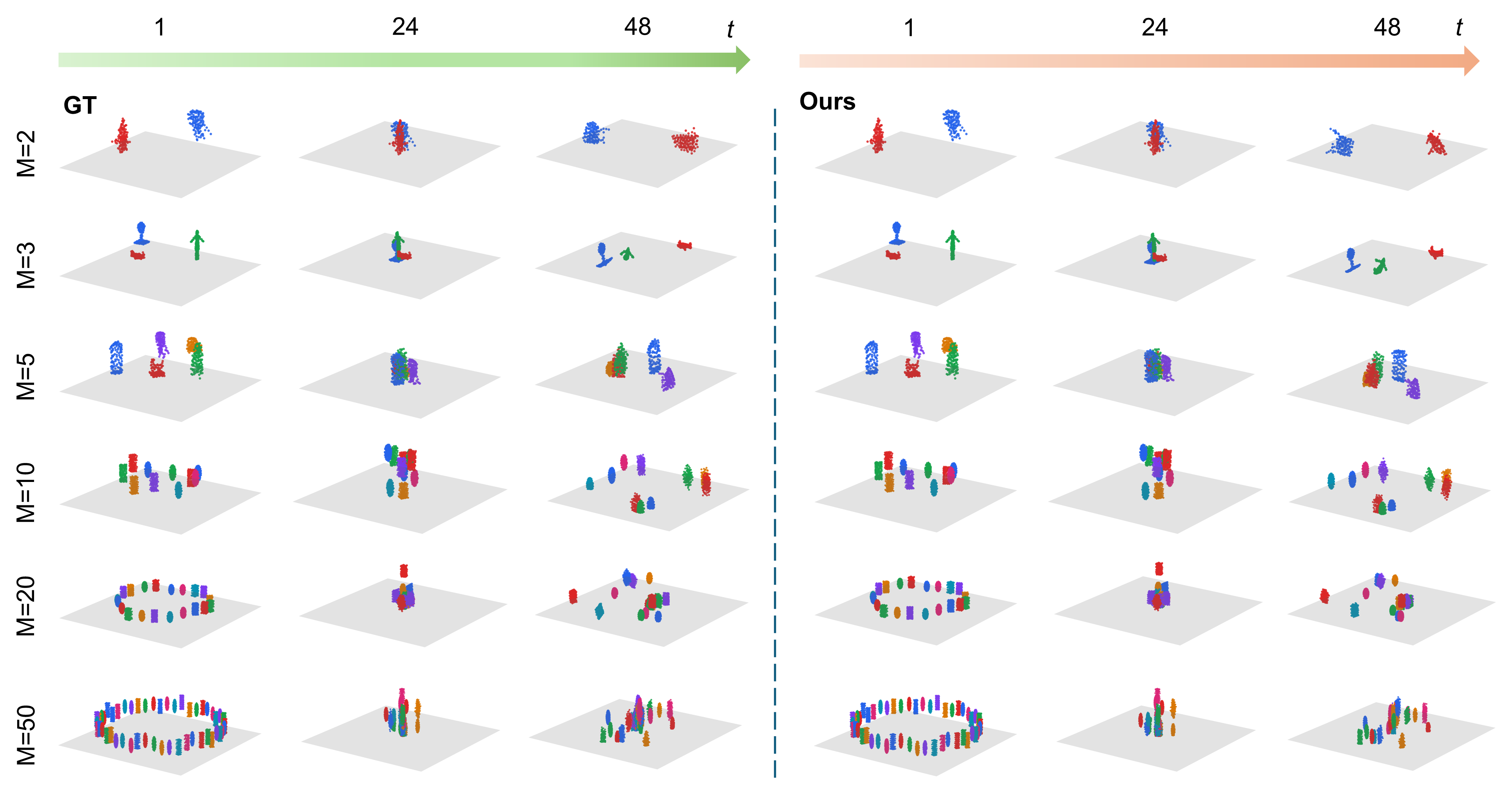}
\caption{Qualitative comparison of ground-truth (GT) and PNEO rollouts at $t=1,24,48$ for scenes with $M=2,3,5,10,20,50$ objects.}
\label{fig:qualitative_rollouts}
\end{figure}

\paragraph{Zero-shot scalability across object counts.}
Figure~\ref{fig:qualitative_rollouts} qualitatively shows the zero-shot rollouts of the same PNEO trained only at $M=2$ when applied to progressively larger multi-object scenes. Table~\ref{tab:scalability} reports the corresponding quantitative results.
Despite the substantial increase in scene cardinality, RE@24 remains within $[0.0451, 0.0970]$ and exhibits no systematic increase with object count. RE@24, RE@48, Pen@24, and S@24 all peak at $M=5$ and subsequently decrease across the larger tested scenes ($M=10, 20, 50$). These results demonstrate that PNEO generalises zero-shot to scenes containing up to 25 times as many objects as those encountered during training, without retraining or fine-tuning.
Additional rollouts under stronger randomisation of the initial object positions, together with their RE values, are provided in Appendix~\ref{app:random_initialisation}, further demonstrating robustness to scene initialisation.

\paragraph{Generalisation across mechanical properties.}
\label{sec:exp_stiffness}
We evaluate PNEO, trained on stiffness values $k\in\{10,20,50,100,200,500\}$, in two-object scenes with homogeneous stiffness pairs $(k,k)$. As shown in Table~\ref{tab:stiffness-re24}, PNEO achieves the lowest mean RE@24 at all six tested stiffnesses. At the unseen stiffnesses $k=2{,}000$, $20{,}000$, and $50{,}000$, PNEO reduces RE@24 by 62.3\%, 28.1\%, and 33.6\%, respectively, relative to the best-performing baseline at each stiffness. Although absolute errors increase at the two highest stiffnesses, PNEO outperforms all baselines even at 100 times the maximum training stiffness.

\Needspace{13\baselineskip}
\paragraph{Zero-shot generalisation across point-cloud resolutions.}
\label{sec:abl_resolution}

\begin{table}[!b]
  \centering
  \setlength{\belowcaptionskip}{5pt}
  \caption{Zero-shot resolution transfer at $M=2$. Relative RE@24 uses 128 particles per object as the reference value.}
  \label{tab:abl_resolution}
  \renewcommand{\arraystretch}{1.55}
  \begin{tabular*}{\linewidth}{@{\extracolsep{\fill}}lcccccc@{}}
    \toprule
    Particles per object & RE@6 & RE@12 & RE@24 & RE@48 & Pen@24 & Relative RE@24 \\
    \midrule
    64              & 0.0003 & 0.0094 & 0.0900 & 0.2100 & 0.0043 & 1.41 \\
    \textbf{128}    & 0.0003 & 0.0062 & 0.0637 & 0.1765 & 0.0077 & 1.00 \\
    256             & 0.0003 & 0.0066 & 0.0945 & 0.2299 & 0.0101 & 1.48 \\
    512             & 0.0003 & 0.0102 & 0.1458 & 0.2918 & 0.0095 & 2.29 \\
    1024 ($S{=}64$) & 0.0000 & 0.0124 & 0.1798 & 0.3048 & 0.0086 & 2.82 \\
    \bottomrule
  \end{tabular*}
\end{table}

We train PNEO with 128 particles per object and test it with 64 to 1024 particles per object (Table~\ref{tab:abl_resolution}). Halving or doubling the particle count raises RE@24 by 41\% or 48\%, respectively. At the highest tested resolution of 1024 particles per object, RE@24 and Pen@24 are 0.1798 and 0.0086, respectively. Overall, PNEO generalises zero-shot across point-cloud resolutions, with the largest drop in positional accuracy at the highest test resolution of 1024 particles per object.

\Needspace{14\baselineskip}
\subsection{Ablation studies}
\label{sec:exp_ablation}

\begin{table}[H]
\centering
\setlength{\belowcaptionskip}{5pt}
\setlength{\tabcolsep}{1.5pt}
\renewcommand{\arraystretch}{1.18}
\begin{minipage}[t]{0.535\linewidth}
\caption{Mean RE@24 across training and evaluation object counts.}
\label{tab:train_count}
\footnotesize
\begin{tabular*}{\linewidth}{@{\extracolsep{\fill}}lccccc@{}}
\toprule
& \multicolumn{5}{c}{Evaluation object count} \\
\cmidrule(lr){2-6}
Train $M$ & $M=2$ & $M=3$ & $M=5$ & $M=10$ & $M=20$ \\
\midrule
2 & 0.0637 & 0.0819 & 0.0970 & 0.0538 & \textbf{0.0502} \\
3 & \textbf{0.0635} & \textbf{0.0814} & 0.0956 & \textbf{0.0529} & 0.0516 \\
5 & 0.0658 & 0.0847 & \textbf{0.0929} & 0.0541 & 0.0548 \\
\bottomrule
\end{tabular*}
\end{minipage}\hfill
\begin{minipage}[t]{0.435\linewidth}
\caption{Data generation and training costs by object count.}
\label{tab:training_cost}
\footnotesize
\begin{tabular*}{\linewidth}{@{\extracolsep{\fill}}lcccc@{}}
\toprule
& \multicolumn{2}{c}{Data generation} & \multicolumn{2}{c}{PNEO training} \\
\cmidrule(lr){2-3}\cmidrule(lr){4-5}
$M$ & s/traj. & CPU h & Time (h) & Peak mem. (GB) \\
\midrule
2 & \textbf{2.9} & \textbf{5.8} & \textbf{16.7} & \textbf{0.68} \\
3 & 7.7 & 15.4 & 18.6 & 1.31 \\
5 & 24.2 & 48.4 & 26.4 & 3.29 \\
\bottomrule
\end{tabular*}
\end{minipage}
\end{table}

\paragraph{Effect of training object count on accuracy.}
\label{sec:abl_traincount}
Table~\ref{tab:train_count} compares PNEO models trained exclusively on scenes with two, three or five objects. In Tables~\ref{tab:train_count} and~\ref{tab:training_cost}, bold indicates the lowest value in each column. Increasing the training object count beyond two yields only marginal reductions in mean RE@24, and these gains are inconsistent across test scene sizes.

\paragraph{Data generation and training costs.}
For each object count in Table~\ref{tab:training_cost}, we estimate the cost of generating 7,200 trajectories from single-core simulations with 32 substeps per frame. We measure training costs separately over 18,432 updates per model on a single NVIDIA GB10. Compared with five-object scenes, two-object scenes reduce estimated data generation time by 88.0\%, training time by 36.7\% and peak GPU memory usage by 79.3\%. These results support our choice of two-object training, showing that the minimal setting for object--object contact suffices to learn a composable interaction law at substantially lower cost.

\subsection{Computational efficiency}
\label{sec:exp_efficiency}

Table~\ref{tab:inference_efficiency} compares mean inference time per autoregressive rollout and peak GPU memory usage across different object counts. With its optimised inference implementation, PNEO achieves the lowest reported runtime at all six evaluated object counts and the lowest peak GPU memory usage at $M\in\{10,20,50\}$. At $M=50$, PNEO requires 1.87\,s per rollout and 293\,MB of GPU memory, compared with 2.35\,s for the fastest baseline (EGNO) and 301\,MB for the most memory-efficient baseline (SGNN). Appendix~\ref{app:efficiency} examines how rollout time varies with scene size.

\begin{table}[H]
\centering
\caption{Mean rollout time (s) and peak GPU memory (MB) by object count $M$. Bold indicates the lowest value in each column. Dashes indicate unreported results.}
\label{tab:inference_efficiency}
\footnotesize
\setlength{\tabcolsep}{2.2pt}
\renewcommand{\arraystretch}{1.12}
\begin{tabular*}{\linewidth}{@{\extracolsep{\fill}}l*{6}{rr}@{}}
\toprule
& \multicolumn{2}{c}{$M=2$} & \multicolumn{2}{c}{$M=3$} & \multicolumn{2}{c}{$M=5$} & \multicolumn{2}{c}{$M=10$} & \multicolumn{2}{c}{$M=20$} & \multicolumn{2}{c}{$M=50$} \\
\cmidrule(lr){2-3}\cmidrule(lr){4-5}\cmidrule(lr){6-7}\cmidrule(lr){8-9}\cmidrule(lr){10-11}\cmidrule(lr){12-13}
Method & s & MB & s & MB & s & MB & s & MB & s & MB & s & MB \\
\midrule
\textbf{PNEO (ours)} & \textbf{0.12} & 138 & \textbf{0.14} & 139 & \textbf{0.22} & 141 & \textbf{0.53} & \textbf{148} & \textbf{1.77} & \textbf{168} & \textbf{1.87} & \textbf{293} \\
\midrule
SBC & 0.45 & 116 & 0.60 & 170 & 0.86 & 241 & 1.82 & 438 & 3.91 & 787 & 23.81 & 1085 \\
EGNO & 0.24 & 444 & 0.44 & 878 & 0.75 & 1702 & 1.69 & 4207 & 4.09 & 15538 & 2.35 & 2500 \\
MeshGraphNets & 1.52 & 95 & 1.79 & 119 & 2.34 & 190 & 3.66 & 261 & 6.61 & 468 & 15.73 & 1035 \\
GNS & 0.89 & 490 & 1.38 & 640 & 2.03 & 862 & 2.24 & 1213 & 3.20 & 1240 & 4.00 & 1834 \\
EqCollide & 0.39 & 160 & 0.47 & 192 & 0.45 & 160 & -- & -- & -- & -- & -- & -- \\
SGNN & 0.34 & 82 & 0.47 & 103 & 0.65 & \textbf{113} & 1.06 & 278 & 2.35 & 531 & 2.81 & 301 \\
TIE & 0.33 & \textbf{49} & 0.47 & \textbf{65} & 0.99 & 114 & 3.48 & 345 & 12.26 & 1258 & 68.73 & 7615 \\
DPI-Net & 0.40 & 156 & 0.65 & 326 & 0.87 & 291 & -- & -- & -- & -- & -- & -- \\
\bottomrule
\end{tabular*}
\end{table}

\section{Conclusion}
\label{sec:conclusion}

We introduced the PNEO for scalable collision dynamics of 3D deformable objects. PNEO learns energy exchange and dissipation on interaction dynamics from two-object collisions and composes the same pairwise energy law over the contact graph of larger scenes. Experiments show that a single model trained only at $M=2$ generalises zero-shot to scenes with up to 50 objects without retraining, while outperforming competing neural simulators across the main multi-object settings. PNEO further generalises across mechanical properties and point-cloud resolutions, supporting the pairwise energy formulation as a scalable representation for multi-object deformable collision dynamics.

\paragraph{Limitations and future work.}
Our current study focuses on collision-dominated dynamics with penalty-based normal contact in a spring--mass benchmark. Future work will extend PNEO to richer contact behaviours, such as friction, sticking, rolling, and sustained static contact. In addition, the spring--mass model provides a simplified approximation of real-world deformable mechanics and may not capture more complex constitutive behaviour. Future work will therefore consider richer mechanical models and investigate the sim-real gap through validation on real deformable-object interactions.

\subsection*{AI use statement}

In this work, large language models (LLMs) were used to assist with the implementation of parts of the research code, the preparation of visualisations, the exploration and refinement of aspects of the methodology, and the editing of the manuscript for clarity and readability. All methodological decisions, implementations, visualisations, experimental results, analyses, and final manuscript content were reviewed and approved by the authors, who take full responsibility for the work, including material developed with LLM assistance.

\bibliography{references}
\bibliographystyle{iclr2027_conference}

\clearpage
\appendix
\section{Supplementary methodology and implementation details}
\label{app:methodology}

\subsection{Contact geometry}
\label{app:contact_geometry}

\paragraph{Object--object contact geometry.}
For an unordered object--object particle pair $\pair=(i,j)$, we define the penetration depth as
\begin{equation}
\delta_\pair
=
2r_p\alpha-\lVert x_i-x_j\rVert,
\label{eq:app_penetration}
\end{equation}
where $r_p$ is the particle radius and $\alpha$ controls the contact margin. Positive $\delta_\pair$ therefore indicates an active compliant contact.

The contact normal is defined along the relative displacement,
\begin{equation}
n_\pair
=
\frac{x_i-x_j}
{\lVert x_i-x_j\rVert},
\label{eq:app_normal}
\end{equation}
and the corresponding normal relative velocity is
\begin{equation}
v^n_\pair
=
(v_i-v_j)^\top n_\pair.
\label{eq:app_normal_velocity}
\end{equation}
Negative $v^n_\pair$ corresponds to an approaching pair and activates the contact-dissipation term in~\eqref{eq:pairscalars}.

\subsection{Object-local mechanical encoder}
\label{app:pneo_encoder}

The mechanical representation module introduced in
Section~\ref{sec:pair} consists of a pointwise particle encoder $\mathcal E_{\theta_E}^{\mathrm{mech}}$ inspired by GNO~\citep{anandkumar2019neural}. The module maps the mechanical field of each particle to a context-aware particle representation and an object-level mechanical descriptor.

\paragraph{Particle embedding.}
The mechanical field $\nodefield_i$ defined in~\eqref{eq:nodefield} is first projected into a $d$-dimensional latent space:
\begin{equation}
h_i
=
\operatorname{SiLU}
\left(
W_{\mathrm{emb}}\nodefield_i+b_{\mathrm{emb}}
\right)
\in\mathbb R^d.
\label{eq:app_encoder_embedding}
\end{equation}
The embedding parameters are $\theta_{\mathrm{emb}}=\{W_{\mathrm{emb}},b_{\mathrm{emb}}\}$. We initialise the initial embedding as $q_i^{(0)}=h_i$.

\paragraph{Object-local GNO encoding.}
The encoder propagates mechanical information over $\ball{x_i}$ defined in Section~\ref{sec:pair}. For each neighbouring pair $(i,j')$ belonging to the same object, the kernel input combines their relative geometry and original mechanical fields:
\begin{equation}
\eta_{ij'}
=
\left[
x_{j'}-x_i,\;
\nodefield_i,\;
\nodefield_{j'}
\right]
\in\mathbb R^{27}.
\label{eq:app_kernel_input}
\end{equation}

At layer $\ell=0,\ldots,L-1$, we parameterise the matrix-valued kernel as
\begin{equation}
\kappa^{(\ell)}(\eta_{ij'})
=
B^{(\ell)}
\operatorname{diag}
\left(
\phi^{(\ell)}(\eta_{ij'})
\right)
A^{(\ell)},
\label{eq:app_factored_kernel}
\end{equation}
where $A^{(\ell)},B^{(\ell)}\in\mathbb R^{d\times d}$ are learnable
bias-free linear maps. The kernel network $\phi^{(\ell)}$ is an MLP with
widths $27\rightarrow d\rightarrow d\rightarrow d$, with SiLU activations
after the first two affine layers.

For each particle, neighbouring latent features are transformed by the kernel
and mean-aggregated within the object-local neighbourhood:
\begin{equation}
u_i^{(\ell)}
=
\frac{1}{|\ball{x_i}|}
\sum_{j'\in\ball{x_i}}
\kappa^{(\ell)}(\eta_{ij'})
q_{j'}^{(\ell)}.
\label{eq:app_kernel_aggregation}
\end{equation}
The aggregate is then combined with a pointwise transformation through a
residual update:
\begin{equation}
q_i^{(\ell+1)}
=
\operatorname{LayerNorm}^{(\ell)}
\left(
q_i^{(\ell)}
+
\operatorname{SiLU}
\left(
W^{(\ell)}q_i^{(\ell)}
+b^{(\ell)}
+u_i^{(\ell)}
\right)
\right).
\label{eq:app_encoder_update}
\end{equation}

After $L$ layers, the context-aware particle representation is
\begin{equation}
\hat h_i=q_i^{(L)}.
\label{eq:app_particle_output}
\end{equation}

\paragraph{Object-level representation.}
For each object $A$, we obtain an object-level mechanical descriptor by
mean-pooling its encoded particle features:
\begin{equation}
\objdesc_A
=
\frac{1}{|\mathcal V_A|}
\sum_{i\in\mathcal V_A}
\hat h_i.
\label{eq:app_object_descriptor}
\end{equation}
For a contact pair with $i\in\mathcal V_A$ and
$j\in\mathcal V_B$, the PNEO head therefore receives the endpoint
representations $\hat h_i,\hat h_j$ together with the corresponding object
descriptors $\objdesc_A,\objdesc_B$.

\paragraph{Implementation details.}
We use $L=2$ for $\mathcal E_{\theta_E}^{\mathrm{mech}}$ with latent dimension $d=128$ and $r=0.25$. The object-local neighbourhood graph and the original mechanical fields are constructed once and reused across all encoder layers within each evaluation.
Although each layer aggregates only within $r$, stacking multiple
layers enlarges the effective receptive field through successive local
interactions. Both neighbourhood aggregation and object-level pooling are restricted to
particles belonging to the same object. Object identity is used only to define
these aggregation domains and is not provided as an input feature. The encoder
is therefore object-local, while all learnable parameters are shared across
objects and scenes.

\subsection{Forward integration and training}
\label{app:integration_training}

Algorithm~\ref{alg:rollout_training} performs forward dynamics at frame
interval $\Delta t$ using contact detection. All forward dynamics are integrated using the \emph{semi-explicit Euler
method}. Each training window uses local frame indices $t=1,\ldots,H+1$, where $H\le T-1$ is the number of prediction steps and the initial state is at $t=1$.

\paragraph{Contact detection and integration branch selection.}
At the beginning of each frame, $\mathrm{Detect}(x_t)$ constructs the
contact map $\mathcal A_{\mathrm{con},t}$ over $M$ objects and the static
environment, and returns $\imode=\mathbf 1[\mathcal A_{\mathrm{con},t}\ne\varnothing]$. We identify candidate pairs using $k$-NN searches between distinct objects and between objects and the environment, then apply the geometric contact criterion. For object--object pairs, an active contact satisfies $\delta_\pair>0$ with zero additional detection margin; object--environment contact uses the normal gap to the environment surface. A nearest neighbour is therefore a candidate, not necessarily an active contact. The same detection procedure refreshes the contact map at each contact substep.
The frame-start detection result directly selects the integration branch.
If contact is detected ($\imode=1$), we enter the contact branch and use PNEO
to compute the pairwise contact potential and Rayleigh dissipation for the
active object--object pairs, as detailed below.
If no contact is detected ($\imode=0$), we advance $(x_t,v_t)$ directly to
$(x_{t+1},v_{t+1})$ by integrating~\eqref{eq:dynamics} with
$\Ucon=\Rcon=0$ over one frame using
$\Sfree$ Euler steps of size $\Delta t/\Sfree$, denoted by
$\mathrm{Euler}_{\Sfree}$ in the algorithm.

\paragraph{Contact substeps.}
Contact dynamics are integrated using the same semi-explicit Euler scheme with $S$ substeps of size $\Delta\tau=\Delta t/S$. We initialise the substep state and contact map as $(x^0,v^0,\Acon^0)=(x_t,v_t,\mathcal A_{\mathrm{con},t})$. At the beginning of each frame in the contact branch, $\nodefield_i$ is first projected by a shared MLP and then processed by $\mathcal E_{\theta_E}^{\mathrm{mech}}$. The resulting $\hat h_i$ and $\objdesc_A$ ($A\in\mathcal O$) are computed once and cached for all $S$ substeps. At substep $q$, the current contact map $\Acon^q$ determines the active contact pairs.
For each active object--object pair, we construct $\xi_\pair^q$
according to~\eqref{eq:pneo_input}. We use $\mathrm{PNEO}_\theta(\xi_\pair^q)$ to denote the mapping in Eqs.~\eqref{eq:pneo}--\eqref{eq:pairscalars} from $\xi_\pair^q$ to the corresponding pairwise potential $U_\pair$ and Rayleigh dissipation $R_\pair$. This mapping is re-evaluated at every substep, while $\hat h_i$ and $\objdesc_A$ are not recomputed. The active pairwise terms are then summed with the remaining contributions in~\eqref{eq:decomposition}, differentiated at the common state $(x^q,v^q)$, and used in the Euler update. The contact map is rebuilt from the updated geometry after each substep, and the final state $(x^S,v^S)$ defines $(x_{t+1},v_{t+1})$. When differentiating the potential and dissipation functions with respect to the physical state, the predicted coefficients $k_\pair$ and $c_\pair$ are frozen within that force evaluation. Their dependence on $\theta$ is retained for training, and the coefficients are re-evaluated from the updated contact state at the next substep.

\begin{algorithm}[!ht]
\caption{PNEO rollout and training}
\label{alg:rollout_training}
\small
\begin{algorithmic}[1]
\Input Initial state $(x_1,v_1)$; reference positions $\{x_i^0\}$;
structural graph $\Gstruct$; environment positions/normals $(x_{\mathrm{env}},n_{\mathrm{env}})$; mass matrix $\matmass$; stiffness $k$; gravity $g$; external forces $\{f^{\mathrm{ext}}_{i,t}\}$; model parameters $\theta$; frame interval $\Delta t$; prediction steps $H$; contact substeps $S$; contact-free Euler steps per frame $\Sfree$; target positions/velocities $\{(x_t^\star,v_t^\star)\}_{t=2}^{H+1}$

\Output Predicted states $\{(x_t,v_t)\}_{t=2}^{H+1}$; training loss $\mathcal L_\theta$; updated training parameters $\theta$

\State $\mathcal L_\theta\gets0$, \quad $\Delta\tau\gets\Delta t/S$
\For{$t=1,\ldots,H$}
  \State $(\mathcal A_{\mathrm{con},t},\imode)\gets\mathrm{Detect}(x_t)$
         \Comment{$k$-NN candidates and geometric contact test}
  \If{$\imode=1$} \Comment{contact detected: evaluate PNEO and integrate}
    \State $(x^0,v^0,\Acon^0)\gets(x_t,v_t,\mathcal A_{\mathrm{con},t})$
           \Comment{frame-start state/map at substep $q=0$}
    \ForAll{$A\in\mathcal O$}
      \State $h_i\gets\operatorname{MLP}(a_i)$ for $i\in\mathcal V_A$
             \Comment{pointwise lifting; Eq.~\ref{eq:app_encoder_embedding}}
      \State $\bigl(\{\hat h_i\}_{i\in\mathcal V_A},\objdesc_A\bigr)\gets
             \mathcal E^{\mathrm{mech}}_{\theta_E}
             \bigl(\{(x_i,\nodefield_i,h_i)\}_{i\in\mathcal V_A};
             \{\ball{x_i}\}_{i\in\mathcal V_A}\bigr)$
              \Comment{Eq.~\ref{eq:mechanical_encoder}}
    \EndFor
    \For{$q=0,\ldots,S-1$}
      \ForAll{object--object pairs $\pair\in\Acon^q$}
        \State Construct $\xi_\pair^q$ from cached representations and $(x^q,v^q)$
               \Comment{Eq.~\ref{eq:pneo_input}}
        \State $(U_\pair,R_\pair)\gets\mathrm{PNEO}_\theta(\xi_\pair^q)$
               \Comment{refresh pairwise terms at every substep}
      \EndFor
      \State Sum pair scalars with structural, environment, and control terms into $\Uth,\Rth$
             \Comment{Eq.~\ref{eq:decomposition}}
      \State $\Fth^q\gets\bigl[-\partial_x\Uth-\partial_v\Rth\bigr]_{(x^q,v^q)}$
             \Comment{total force; Eq.~\ref{eq:dynamics}}
      \State $v^{q+1}\gets v^q+\Delta\tau\,\matmass^{-1}\Fth^q$,\quad
              $x^{q+1}\gets x^q+\Delta\tau\,v^{q+1}$
      \State $(\Acon^{q+1},\imode)\gets\mathrm{Detect}(x^{q+1})$
             \Comment{repeat contact detection for the next substep}
    \EndFor
    \State $(x_{t+1},v_{t+1})\gets(x^S,v^S)$
           \Comment{final state after $S$ contact substeps}
  \Else
    \State $(x_{t+1},v_{t+1})\gets\mathrm{Euler}_{\Sfree}\bigl((x_t,v_t);\Delta t\bigr)$
           \Comment{free motion with $\Ucon=\Rcon=0$; Eq.~\ref{eq:dynamics}}
  \EndIf
  \State $\mathcal L_\theta\gets\mathcal L_\theta+\dfrac{\omega_t}{Z}
         \ell\bigl(x_{t+1},v_{t+1};x_{t+1}^\star,v_{t+1}^\star\bigr)$
         \Comment{Eq.~\ref{eq:training_loss}}
\EndFor
\State $\theta\gets\mathrm{AdamW}(\theta,\nabla_\theta\mathcal L_\theta)$
\end{algorithmic}
\end{algorithm}

\paragraph{Training objective.}
Training is performed on $H$-step two-object rollout windows with ground-truth states $(x_t^\star,v_t^\star)$ and perturbations applied to the initial state at $t=1$. The accumulated rollout loss is used to update the model parameters with AdamW. Let $\ell_t
= \ell(x_{t+1},v_{t+1}; x_{t+1}^\star,v_{t+1}^\star)$ denote the loss between the predicted and target states at frame $t+1$. The training objective combines position, velocity, structural strain, and penetration losses,
\begin{equation}
\begin{aligned}
\mathcal L_\theta
&=
\frac{1}{Z}
\sum_{t=1}^{H}
\omega_t\ell_t,
\qquad
\omega_t
=
\gamma^{t-1}
\bigl(1+\lambda_{\mathrm{con}}\imode_{t+1}^\star\bigr),
\qquad
Z
=
\sum_{t=1}^{H}\omega_t,
\\
\ell_t
&=
\lambda_x\mathcal L_{x,t}
+\lambda_v\mathcal L_{v,t}
+\lambda_s\mathcal L_{\mathrm{str},t}
+\lambda_{\mathrm{pen}}\mathcal L_{\mathrm{pen},t}.
\end{aligned}
\label{eq:training_loss}
\end{equation}
where $\gamma$ controls horizon decay, i.e., choosing $0<\gamma<1$ downweights later frames to reduce the influence of accumulated rollout errors. The $\lambda$ terms denote loss weights, and
$\imode_{t+1}^\star$ equals one if inter-object contact
is detected in the target state $x_{t+1}^\star$ and zero otherwise,
increasing the weight of contact frames. This ground-truth indicator
excludes environment contacts; the algorithm's contact indicator
$\imode$ uses the simulated state and includes object--environment
contacts. Let $\mathcal H_\beta$ denote the mean smooth-$L_1$ loss with transition parameter $\beta$. The state losses are
\begin{equation}
\mathcal L_{x,t}
=
\mathcal H_1
\left(
\frac{x_{t+1}-x_{t+1}^\star}{s_x}
\right),
\qquad
\mathcal L_{v,t}
=
\mathcal H_1
\left(
\frac{v_{t+1}-v_{t+1}^\star}{s_v}
\right),
\label{eq:state_losses}
\end{equation}
where $s_x$ and $s_v$ are data-derived normalisation scales. The structural loss applies $\mathcal H_{0.25}$ to the predicted--target differences in edge strain
\[
\epsilon_{ij}(x)
=
\frac{\|x_i-x_j\|}{\restlen_{ij}}-1,
\qquad
(i,j)\in\Estruct.
\]
The penetration loss penalises inter-object penetration exceeding the
corresponding target value. For this loss, $\delta_\pair(x)$ is evaluated
using~\eqref{eq:app_penetration} with $\alpha=1$, giving a contact margin
of $2r_p$. Let $\mathcal S_A\subseteq\mathcal V_A$ be the particles
sampled from object $A$ for loss evaluation. For each pair of distinct
objects $A,B\in\mathcal O$ with $A<B$ under a fixed ordering of object labels
(so each unordered object pair is counted once), let $\mathcal C_{t+1}^{AB}$ denote the set of sampled
particle pairs $\pair=(i,j)$ (definition is similar to~\eqref{eq:cross_object_contacts} but on two objects), with $i\in\mathcal S_A$ and
$j\in\mathcal S_B$, that are in active contact in either the predicted
state $x_{t+1}$ or the target state $x_{t+1}^\star$ at frame $t+1$:
\[
\mathcal C_{t+1}^{AB}
=\left\{\pair=(i,j)\in\mathcal S_A\times\mathcal S_B:
\delta_\pair(x_{t+1})>0\ \text{or}\
\delta_\pair(x_{t+1}^\star)>0\right\},\qquad A<B.
\]
The normalised mean excess penetration is then
\begin{equation}
\mathcal L_{\mathrm{pen},t}
=\sum_{A<B}
\frac{
\displaystyle\sum_{\pair\in\mathcal C_{t+1}^{AB}}
\relu\!\left(
\relu\!\left(\delta_\pair(x_{t+1})\right)
-\relu\!\left(\delta_\pair(x_{t+1}^\star)\right)
\right)
}{2r_p\,\max\!\left(1,|\mathcal C_{t+1}^{AB}|\right)}.
\label{eq:penetration_loss}
\end{equation}

\section{Supplementary experimental results}
\label{app:experiments}

\subsection{Dataset and Simulation Benchmark}
\label{app:dataset_generation}

We construct a multi-object point-cloud benchmark for deformable-body dynamics using a spring--mass simulator. Object geometries are retrieved from the PhysCtrl~\citep{physctrl2025} asset library, downsampled to 128 particles using farthest-point sampling, and scaled to unit diameter. Each rollout contains $M$ dynamic objects interacting with a ground plane represented by 1,024 points. We record per-frame particle positions and velocities, object identities, ground geometry, object stiffness values, and control signals. The benchmark contains 12,032 / 7,200 / 7,200 rollouts for $M=2/3/5$, respectively, with stiffness values spanning $k\in\{10,20,50,100,200,500\}$. Each trajectory consists of 48 frames at 24 FPS.

\paragraph{Simulator.}
Each deformable object is represented by a particle system connected through a hidden spring graph comprising symmetric 18-neighbour edges, a minimum spanning tree, and eight randomly sampled long-range springs per particle. We use rest-length-normalised strain energy so that the prescribed stiffness $k$ remains independent of particle sampling density. Object--object and object--ground contacts are modelled using a penalty-based contact law. For object--object contact, forces are activated when the distance between a particle pair falls below $2r_p$, with $r_p=0.04$, and normal contact damping uses a damping ratio of $0.2$. Gravity is set to $(0,-4,0)$. All trajectories are integrated using semi-implicit Euler with 32 substeps per frame.

\paragraph{Scene generation and control.}
Objects are initially placed along a circular ring above the ground, with random yaw rotations and positional perturbations of up to 30\% of the nominal inter-object spacing for spatial randomness. They are assigned inward velocities with magnitudes sampled from $v\sim\mathcal U[1.0,1.8]$, producing trajectories that include object--object collisions, ground contact, deformation, and eventual settling. Object stiffnesses are assigned either homogeneously or heterogeneously, where the latter involves varying stiffness values across different springs of the same object. In 50\% of episodes, one object additionally receives a local pushing force applied to approximately 10\% of its particles for 3--8 frames, with force magnitude sampled from $\mathcal U[2,8]$. The resulting per-particle force is provided to all models as an input control. To evaluate generalisation to unseen object counts, we additionally generate independent test scenes with geometries not used for training, including scenes with $M=10$, $20$, and $50$ objects.

\paragraph{Dataset split and evaluation.}
For training, we use a deterministic 90/10 episode-level split and a rollout curriculum with a maximum training horizon of 24 steps. We index the 48 stored states by $t=1,\ldots,48$. At evaluation time, all methods are rolled out autoregressively from the initial state at $t=1$ under identical initial conditions and controls. We report performance at requested prediction horizons $H\in\{6,12,24,48\}$, using the frame index $h=\min(H+1,48)$ defined in~\eqref{eq:rollout_error}; the final stored frame is reached after 47 prediction steps.

\subsection{Supplementary results for multi-object rollout prediction}
\label{app:multi_object_rollout}

This section provides supplementary results that complement Section~\ref{sec:exp_main} with strain accuracy measurements,
zero-shot transfer, and collision-aligned rollout errors.

\paragraph{Strain accuracy.}
Table~\ref{tab:strain_baselines} evaluates deformation accuracy on the inferred structural graph.
PNEO achieves the lowest mean strain error at every prediction horizon and object count.
Compared with MeshGraphNets (the best-performing baseline at both longer horizons), PNEO reduces S@24 by 51.1\%--58.5\% and S@48 by 53.0\%--53.5\%.
These results complement the trajectory-level comparison in Table~\ref{tab:main_perM}, demonstrating that PNEO accurately captures both particle motion and the internal deformation of individual objects throughout the rollout.

\begin{table}[htbp]
\centering
\caption{Strain error for the comparison in Table~\ref{tab:main_perM}.
S@$H$ averages the absolute edge-strain error over predicted frames $t=2,\ldots,h$, where $h=\min(H+1,T)$ and $T=48$, as in~\eqref{eq:rollout_error}.}
\label{tab:strain_baselines}
\small
\setlength{\tabcolsep}{4pt}
\resizebox{\textwidth}{!}{%
\begin{tabular}{l cccc cccc cccc}
\toprule
& \multicolumn{4}{c}{$M=2$} & \multicolumn{4}{c}{$M=3$} & \multicolumn{4}{c}{$M=5$} \\
\cmidrule(lr){2-5} \cmidrule(lr){6-9} \cmidrule(lr){10-13}
Method & S@6 & S@12 & S@24 & S@48 & S@6 & S@12 & S@24 & S@48 & S@6 & S@12 & S@24 & S@48 \\
\midrule
\textbf{Ours ($M{=}2$)} & \textbf{0.0000} & \textbf{0.0017} & \textbf{0.0201} & \textbf{0.0290} & \textbf{0.0000} & \textbf{0.0026} & \textbf{0.0196} & \textbf{0.0263} & \textbf{0.0006} & \textbf{0.0056} & \textbf{0.0235} & \textbf{0.0290} \\
SBC            & 0.0091 & 0.0176 & 0.0598 & 0.1199 & 0.0125 & 0.0248 & 0.0747 & 0.1436 & 0.0151 & 0.0303 & 0.0770 & 0.1399 \\
EGNO           & 0.0325 & 0.0751 & 0.1631 & 0.2717 & 0.0377 & 0.0834 & 0.1659 & 0.2791 & 0.0361 & 0.0890 & 0.1985 & 0.3660 \\
MeshGraphNets  & 0.0143 & 0.0172 & 0.0442 & 0.0617 & 0.0115 & 0.0199 & 0.0472 & 0.0563 & 0.0199 & 0.0250 & 0.0481 & 0.0624 \\
GNS            & 0.0086 & 0.0207 & 0.0780 & 0.1504 & 0.0113 & 0.0261 & 0.0776 & 0.1238 & 0.0132 & 0.0330 & 0.0881 & 0.1593 \\
EqCollide      & 0.0058 & 0.0138 & 0.0534 & 0.0801 & 0.0061 & 0.0166 & 0.0556 & 0.0897 & 0.0073 & 0.0224 & 0.0666 & 0.1026 \\
SGNN           & 0.0193 & 0.0398 & 0.0877 & 0.1386 & 0.0083 & 0.0218 & 0.0605 & 0.1149 & 0.0246 & 0.0459 & 0.0961 & 0.1568 \\
TIE            & 0.0402 & 0.0942 & 0.2100 & 0.2998 & 0.0238 & 0.0601 & 0.1370 & 0.1769 & 0.0212 & 0.0617 & 0.1437 & 0.2156 \\
DPI-Net        & 0.0554 & 0.1183 & 0.2270 & 0.3110 & 0.0498 & 0.1091 & 0.1799 & 0.2222 & 0.0436 & 0.0915 & 0.1644 & 0.2157 \\
\bottomrule
\end{tabular}}
\end{table}

\paragraph{Zero-shot transfer to unseen object counts.}
\label{app:zeroshot}
Table~\ref{tab:zeroshot} compares the zero-shot generalisation of PNEO and competing methods across different object counts.
All methods are trained exclusively on two-object scenes and evaluated without retraining or fine-tuning.
We omit DPI-Net because the architecture used in our experiments does not support zero-shot evaluation at unseen object counts.
PNEO achieves the lowest mean RE@24 at every evaluated object count.
At the four unseen object counts, PNEO reduces mean RE@24 by 51.0\% to 71.2\% relative to the best-performing baseline at each count.
These results demonstrate the effectiveness of composing learned pairwise interactions for zero-shot generalisation to larger multi-object scenes.

\begin{table}[htbp]
\centering
\caption{Zero-shot generalisation across object counts. All methods are trained at $M=2$. We report mean RE@24 at the training object count and at four unseen object counts.}
\label{tab:zeroshot}
\small
\setlength{\tabcolsep}{8pt}
\begin{tabular}{lccccc}
\toprule
& \multicolumn{5}{c}{Mean RE@24 $\downarrow$ by evaluation object count} \\
\cmidrule(lr){2-6}
Method & $M=2$ & $M=3$ & $M=5$ & $M=10$ & $M=20$ \\
\midrule
\textbf{Ours (PNEO)} & \textbf{0.0637} & \textbf{0.0819} & \textbf{0.0970} & \textbf{0.0538} & \textbf{0.0502} \\
\midrule
SBC             & 0.1953 & 0.2393 & 0.1995 & 0.1601 & 0.1743 \\
EGNO            & 0.4762 & 0.4457 & 2.3084 & 0.4843 & 0.6123 \\
MeshGraphNets   & 0.2098 & 0.2282 & 0.1979 & 0.2775 & 0.3003 \\
GNS             & 0.2365 & 0.2899 & 0.2722 & 0.2782 & 0.2913 \\
EqCollide       & 0.2905 & 0.3382 & 0.4201 & 0.4206 & 0.4987 \\
SGNN            & 0.2821 & 0.3076 & 0.2701 & 0.4000 & 0.5037 \\
TIE             & 0.3327 & 0.3584 & 0.3792 & 0.3884 & 0.5189 \\
\bottomrule
\end{tabular}
\end{table}

\paragraph{Rollout accuracy at and after first contact.}
\label{app:collision_train_test}

To assess collision-response accuracy separately from errors accumulated during preceding free motion, we evaluate each model around its first predicted object--object contact.
Table~\ref{tab:collision_aligned} reports RE at the predicted contact frame $t_c$ and at $t_c+10$ and $t_c+20$, comparing predicted and ground-truth positions at the same absolute frames.
PNEO achieves the lowest mean RE at all three collision-aligned horizons for every evaluated object count.
Its error remains low at contact onset and accumulates more slowly over the subsequent 20 frames than that of any baseline method.
At $t_c+20$, PNEO reduces RE by 51.2\% to 66.2\% relative to the best-performing baseline at each object count.
These results further support the accuracy of the learned pairwise interaction law during and after contact, including under zero-shot evaluation at $M=3$ and $M=5$.

\begin{table*}[ht!]
\centering
\caption{Mean RE at the first predicted object--object contact frame $t_c$ and at $t_c{+}10$ and $t_c{+}20$. PNEO is trained only at $M=2$ and evaluated zero-shot at $M\in\{3,5\}$. Baselines are trained at the evaluated object count.}
\label{tab:collision_aligned}
\small
\setlength{\tabcolsep}{4pt}
\begin{tabular}{l ccc ccc ccc}
\toprule
& \multicolumn{3}{c}{$M=2$} & \multicolumn{3}{c}{$M=3$} & \multicolumn{3}{c}{$M=5$} \\
\cmidrule(lr){2-4} \cmidrule(lr){5-7} \cmidrule(lr){8-10}
Method & $t_c$ & $t_c{+}10$ & $t_c{+}20$ & $t_c$ & $t_c{+}10$ & $t_c{+}20$ & $t_c$ & $t_c{+}10$ & $t_c{+}20$ \\
\midrule
\textbf{Ours} & \textbf{0.0012} & \textbf{0.0447} & \textbf{0.0895} & \textbf{0.0004} & \textbf{0.0466} & \textbf{0.1035} & \textbf{0.0001} & \textbf{0.0183} & \textbf{0.0826} \\
SBC           & 0.0292 & 0.1413 & 0.2417 & 0.0181 & 0.1619 & 0.3060 & 0.0053 & 0.0653 & 0.2057 \\
EGNO          & 0.3270 & 0.4723 & 0.5287 & 0.2313 & 0.4989 & 0.6199 & 0.0190 & 0.4307 & 0.4954 \\
MeshGraphNets & 0.0517 & 0.1604 & 0.2634 & 0.0498 & 0.1716 & 0.3230 & 0.0072 & 0.0726 & 0.1692 \\
GNS           & 0.0521 & 0.1807 & 0.2889 & 0.0446 & 0.1948 & 0.3622 & 0.0056 & 0.1032 & 0.2330 \\
EqCollide     & 0.1068 & 0.2483 & 0.3322 & 0.0853 & 0.2265 & 0.3672 & 0.0301 & 0.1344 & 0.2739 \\
SGNN          & 0.0756 & 0.2305 & 0.3221 & 0.0608 & 0.1914 & 0.3542 & 0.0134 & 0.1366 & 0.2427 \\
TIE           & 0.1582 & 0.2988 & 0.3703 & 0.1198 & 0.2545 & 0.3809 & 0.0166 & 0.1592 & 0.2956 \\
DPI-Net       & 0.1689 & 0.2900 & 0.3548 & 0.2012 & 0.2810 & 0.3946 & 0.0313 & 0.2306 & 0.3408 \\
\bottomrule
\end{tabular}
\end{table*}

\begingroup
\setlength{\intextsep}{6pt}
\Needspace{8\baselineskip}
\subsection{Rollout time and scene size}
\label{app:efficiency}

\begin{wraptable}{r}{0.38\linewidth}
\centering
\setlength{\belowcaptionskip}{4pt}
\caption{Valid interaction pairs and mean inference time across object counts.}
\label{tab}
\footnotesize
\setlength{\tabcolsep}{3pt}
\renewcommand{\arraystretch}{1.2}
\begin{tabular*}{\linewidth}{@{\hspace{2pt}\extracolsep{\fill}}ccc@{\hspace{2pt}}}
\toprule
$M$ & \shortstack{Mean rollout time\\(s) $\downarrow$}
& \shortstack{Valid interaction\\pairs} \\
\midrule
20 & 1.772 & 160--190 \\
50 & 1.872 & 64--80 \\
\bottomrule
\end{tabular*}
\end{wraptable}

\paragraph{Marginal runtime increase with scene size.}
Increasing the object count from $M=20$ to $M=50$ results in only a 5.6\% increase in mean rollout time, from 1.772\,s to 1.872\,s, as shown in Table~\ref{tab}. This marginal increase can be attributed to the number of valid interaction pairs rather than the object count alone. Specifically, the $M=50$ scenes occupy a larger spatial domain to accommodate additional objects, resulting in fewer nearby interacting pairs. As shown in Table~\ref{tab}, the number of valid interaction pairs decreases from \mbox{160--190} at $M=20$ to \mbox{64--80} at $M=50$. Since each valid interaction pair requires a PNEO evaluation, the reduced pairwise workload partially offsets the additional computational cost of rolling out a larger number of objects.

\WFclear

\subsection{Rollout prediction under randomised initial positions}
\label{app:random_initialisation}

Figure~\ref{fig:random_initialisation_rollouts} shows additional rollouts for
$M\in\{2,3,5,10,20\}$ under stronger randomisation of the initial object
positions compared to those in Figure~\ref{fig:qualitative_rollouts}. The same PNEO trained
only at $M=2$ is evaluated without retraining. The annotated RE values quantify
rollout accuracy under these more varied initial configurations.

\begin{figure}[H]
\centering
\includegraphics[width=\linewidth]{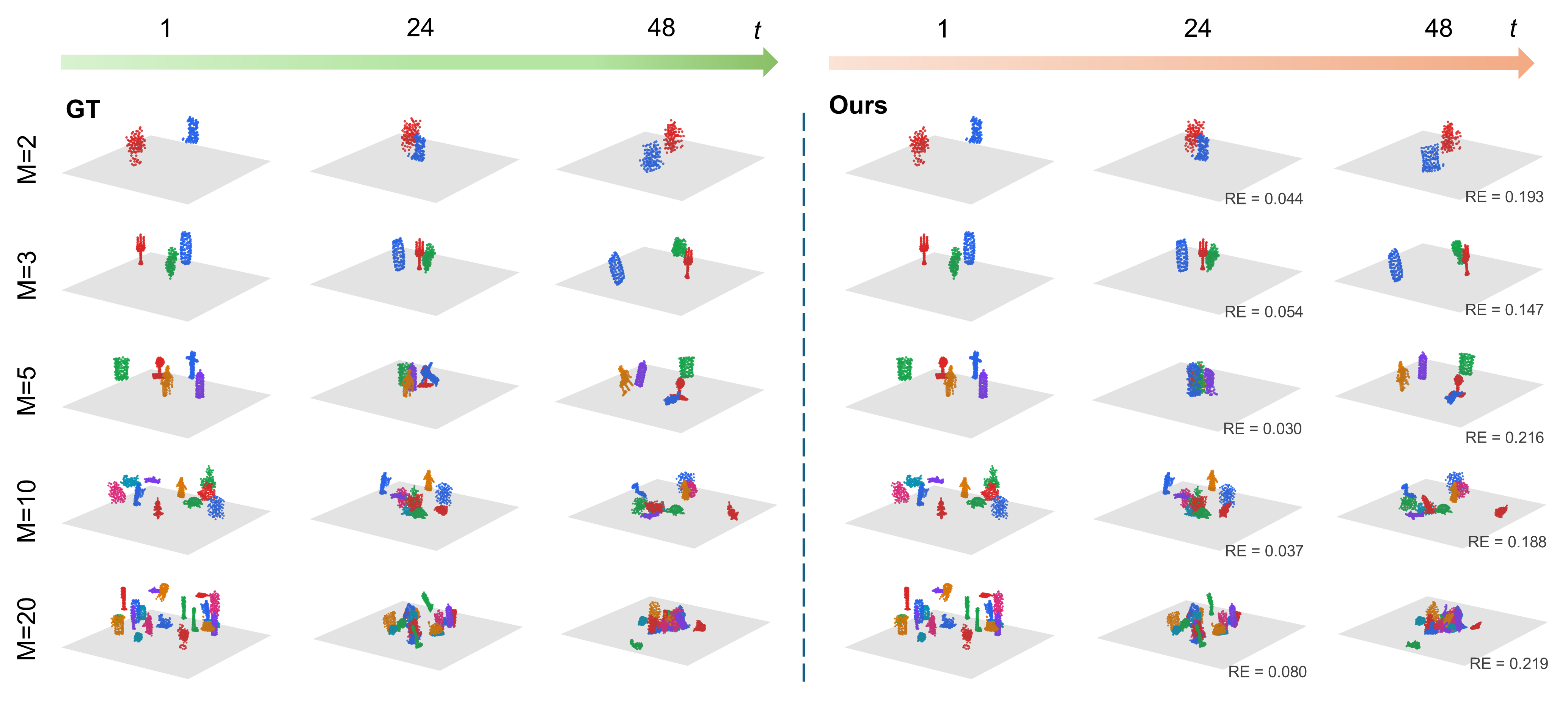}
\caption{Supplementary rollouts at $t=1,24,48$ for $M=2,3,5,10,20$, with RE values annotated for the predicted states at $t=24$ and $t=48$.}
\label{fig:random_initialisation_rollouts}
\end{figure}
\par
\endgroup

\clearpage
\subsection{Variation across training seeds}
\label{app:seed_variability}

We report the mean and standard deviation of RE@24 and RE@48 across three independent training seeds. Each seed contributes one error value per horizon and object count, averaged over the evaluation episodes.

\begin{table}[H]
\centering
\caption{Variation across training seeds for the main comparison in Table~\ref{tab:main_perM}.}
\label{tab:seed_main}
\footnotesize
\setlength{\tabcolsep}{3.5pt}
\renewcommand{\arraystretch}{1.2}
\resizebox{\linewidth}{!}{%
\begin{tabular}{@{}lcccccc@{}}
\toprule
& \multicolumn{2}{c}{$M=2$} & \multicolumn{2}{c}{$M=3$} & \multicolumn{2}{c}{$M=5$} \\
\cmidrule(lr){2-3}\cmidrule(lr){4-5}\cmidrule(lr){6-7}
Method & RE@24 & RE@48 & RE@24 & RE@48 & RE@24 & RE@48 \\
\midrule
PNEO           & $0.0637\,{\pm}\,0.0014$ & $0.1765\,{\pm}\,0.0125$ & $0.0819\,{\pm}\,0.0024$ & $0.2014\,{\pm}\,0.0079$ & $0.0970\,{\pm}\,0.0039$ & $0.2292\,{\pm}\,0.0039$ \\
\midrule
SBC            & $0.1953\,{\pm}\,0.0080$ & $0.3792\,{\pm}\,0.0182$ & $0.2592\,{\pm}\,0.0182$ & $0.5010\,{\pm}\,0.0622$ & $0.2318\,{\pm}\,0.0149$ & $0.4943\,{\pm}\,0.0151$ \\
EGNO           & $0.4762\,{\pm}\,0.0255$ & $0.6101\,{\pm}\,0.0738$ & $0.5500\,{\pm}\,0.0202$ & $0.8518\,{\pm}\,0.0285$ & $0.5072\,{\pm}\,0.0517$ & $0.7170\,{\pm}\,0.0588$ \\
MeshGraphNets  & $0.2098\,{\pm}\,0.0270$ & $0.4266\,{\pm}\,0.0395$ & $0.2702\,{\pm}\,0.0090$ & $0.5721\,{\pm}\,0.0335$ & $0.1907\,{\pm}\,0.0153$ & $0.4151\,{\pm}\,0.0216$ \\
GNS            & $0.2365\,{\pm}\,0.0089$ & $0.4168\,{\pm}\,0.0099$ & $0.2989\,{\pm}\,0.0091$ & $0.6419\,{\pm}\,0.0176$ & $0.2593\,{\pm}\,0.0211$ & $0.5414\,{\pm}\,0.0320$ \\
EqCollide      & $0.2905\,{\pm}\,0.0359$ & $0.4808\,{\pm}\,0.0309$ & $0.3092\,{\pm}\,0.0109$ & $0.6527\,{\pm}\,0.0312$ & $0.2944\,{\pm}\,0.0138$ & $0.5119\,{\pm}\,0.0201$ \\
SGNN           & $0.2821\,{\pm}\,0.0351$ & $0.4624\,{\pm}\,0.0372$ & $0.2944\,{\pm}\,0.0088$ & $0.5997\,{\pm}\,0.0693$ & $0.2642\,{\pm}\,0.0138$ & $0.4742\,{\pm}\,0.0500$ \\
TIE            & $0.3327\,{\pm}\,0.0613$ & $0.4713\,{\pm}\,0.0944$ & $0.3340\,{\pm}\,0.0221$ & $0.5997\,{\pm}\,0.0262$ & $0.3170\,{\pm}\,0.0203$ & $0.5406\,{\pm}\,0.0169$ \\
DPI-Net        & $0.3310\,{\pm}\,0.0244$ & $0.4342\,{\pm}\,0.0014$ & $0.3583\,{\pm}\,0.0040$ & $0.6039\,{\pm}\,0.0586$ & $0.3629\,{\pm}\,0.0368$ & $0.5953\,{\pm}\,0.0789$ \\
\bottomrule
\end{tabular}}
\end{table}

\begin{table}[H]
\centering
\caption{Object-count generalisation of PNEO trained only at $M=2$ (Table~\ref{tab:scalability}). Entries report the mean $\pm$ standard deviation across three training seeds.}
\label{tab:seed_scalability}
\small
\renewcommand{\arraystretch}{1.2}
\begin{tabular}{@{}rcc@{}}
\toprule
$M$ & RE@24 & RE@48 \\
\midrule
2  & $0.0637 \pm 0.0014$ & $0.1765 \pm 0.0125$ \\
3  & $0.0819 \pm 0.0024$ & $0.2014 \pm 0.0079$ \\
5  & $0.0970 \pm 0.0039$ & $0.2292 \pm 0.0039$ \\
10 & $0.0538 \pm 0.0034$ & $0.1333 \pm 0.0050$ \\
20 & $0.0502 \pm 0.0026$ & $0.1242 \pm 0.0023$ \\
50 & $0.0451 \pm 0.0031$ & $0.0789 \pm 0.0019$ \\
\bottomrule
\end{tabular}
\end{table}

\end{document}